\documentclass[aps,prb,twocolumn,superscriptaddress,nofootinbib,10pt]{revtex4-2}

\usepackage[T1]{fontenc}
\usepackage{lmodern}
\usepackage{amsmath,amssymb,bm}
\usepackage{graphicx}
\usepackage{booktabs}
\usepackage{placeins}
\usepackage[colorlinks=true,linkcolor=blue,citecolor=blue,urlcolor=blue]{hyperref}
\usepackage{orcidlink}
\graphicspath{{./}{figures/}}

\newcommand{\dd}{\mathrm{d}}
\newcommand{\Mpl}{M_{\rm Pl}}
\newcommand{\PBH}{\mathrm{PBH}}
\newcommand{\Msun}{M_\odot}
\newcommand{\Mpc}{\mathrm{Mpc}^{-1}}
\newcommand{\spec}{\Delta^2_\zeta}
\newcommand{\specx}[1]{\Delta^2_{\zeta,\mathrm{#1}}}

\begin{document}

\title{Can open EFT of inflation generate Supermassive primordial black holes?}

\author{Sayantan Choudhury\,\orcidlink{0000-0002-0459-3873}}
\email{sayantan_ccsp@sgtuniversity.org}
\affiliation{Centre for Cosmology and Science Popularization (CCSP), SGT University, Gurugram, Delhi-NCR, Haryana 122505, India}

\author{Soumen Das\,\orcidlink{0009-0006-7393-3903}}
\email{soumen.das@cuap.edu.in}
\affiliation{Department of Space Science and Technology, Central University of Andhra Pradesh, Janthalur, Andhra Pradesh 515701, India}

\author{Bharti Kaushik\,\orcidlink{0009-0005-4989-1945}}
\email{kaushikb573@gmail.com}
\affiliation{School of Basic and Applied Sciences (SBAS), SGT University, Gurugram, Delhi-NCR, Haryana 122505, India}

\author{Sudhakar Panda\,\orcidlink{0000-0001-9434-0505}}
\email{panda@niser.ac.in}
\affiliation{Centre for Cosmology and Science Popularization (CCSP), SGT University, Gurugram, Delhi-NCR, Haryana 122505, India}
\affiliation{School of Physical Sciences, National Institute of Science Education and Research, Bhubaneswar, Odisha 752050, India}

\date{\today}

\begin{abstract}
A brief period of slow roll inflation can induce a large non-Gaussianity in the inflationary perturbations so that they can form primordial black holes (PBHs). Here we consider an open quantum system description of the inflaton perturbations within the Schwinger--Keldysh open effective field theory. In addition to the inflaton dynamics, the effect of an unobserved environment introduces an additional damping and a random noise to the mode function. The closed system is recovered, with identical sound speed, by erasing the environment. We investigate the effects of two templates, one normalised to a value of $10^{-5}$ (closed curve) and another normalised to $10^{-2}$ (open curve), each with their respective spectral peak at $k\simeq1.7\times10^{2}\,\mathrm{Mpc}^{-1}$. This is equivalent to SMBH seed masses of $10^{8}\,M_\odot$. We then compare these to the CMB, Lyman-$\alpha$, COBE/FIRAS, FOSSIL, SKA and LISA data. The $\mu$-distortion constraint currently represents the main probe and the mass range for the Little Red Dot most appropriately corresponds to this. Under Gaussian statistics, the power spectrum yields $\log_{10}f_{\rm PBH}\simeq-62$, well beyond the detectable range. The Hawking lifetime of such black holes is of order $2\times10^{91}$ years.
\end{abstract}

\maketitle

\section{Introduction}\label{sec:intro}

Quantum noise in the background field gets converted into classical metric perturbations \cite{Guth1981,Starobinsky1980}. The amplitude of these is set by the CMB to be $\spec\simeq2.1\times10^{-9}$ on large scales. Primordial black holes are created when a small scale perturbation, once it re-enters the horizon, has a large enough amplitude to cause a region to collapse. Gaussian analysis suggests that the local amplitude should be around $10^{-2}$, but this does depend on the spectral shape, averaging kernel, definition of collapse and the nature of the statistics \cite{Carr1975,GreenKavanagh2021,Young2020}. It is important that models can create a large amplitude whilst maintaining CMB normalisation on large scales. This can be achieved by single field models which exhibit an intermediate ultra-slow roll (USR) epoch between two slow-rolls (SR1 and SR2) \cite{Ivanov1994,Namjoo2013,MishraSahni2020}. During USR, the inflaton speed and slow-roll parameter scale as $a^{-3}$ and $a^{-6}$ respectively. Consequently, super-horizon curvature perturbations are amplified. The resultant power spectrum is thus dependent upon both the duration of USR and the matching of perturbations at either end of this period.

Within the conventional approach these quantum fluctuations are treated independently. There has been discussion as to whether significant non-Gaussianity can arise in this case due to quantum loop corrections \cite{PBHReviewRef067,PBHReviewRef074,PBHReviewRef082}. An extensive review of the sources of significant non-Gaussianity, the limitations imposed on monochromatic PBH formation by loop corrections and methods devised to bypass these limitations (for example; Galileon inflation, multistep phase transitions, stochastic effective models and dynamical renormalisation group re-summation), can be found in Ref.~\cite{ChoudhurySami2024Review}. Here we consider the macroscopic variables to be a subsystem which is non-Markovianally coupled to unmonitored environmental variables. Integrating over the environment produces a bi-partite influence functional. This comprises a retarded component that modifies the subsystem evolution, and a noise component which drives random subsystem behaviour \cite{FeynmanVernon1963,Schwinger1961}. The Schwinger--Keldysh (SK) framework separates these two elements. It has been used to study inflation in Refs.~Ag\'ui Salcedo, Colas and Pajer, where it was implemented as an open effective field theory \cite{ChoudhuryEtAl2024OpenEFT}. Further work can be found in Refs.~\cite{ColasLectures2025,ColasPurity2024,ColasOpenGravity2026}. Related SK and open-system methods have been used for thermalisation after a quench \cite{BanerjeeThermalization2021}, for cosmological out-of-time-ordered correlators \cite{ChoudhuryCosmoOTOC2020,ChoudhuryCosmoOTOC2021,ChoudhurySKQIO2022}, for entanglement and circuit complexity in quenched systems \cite{ChoudhuryEntQuench2022,ChoudhuryCCQuench2022}, and, with a Markovian master equation, for atoms in de Sitter space \cite{AkhtarOQE2019}. Earlier PBH models by Choudhury and collaborators \cite{SayantanPBH2014,ChoudhurySami2024Review} provide the inflationary context.

Interest in this area arises due to observations. The JWST has detected small red objects (Little Red Dots; LRDs) at high redshifts ($z\gtrsim4$) that exhibit extended emission lines. These have black hole masses spanning approximately $10^{6}$ to $10^{9}\,\Msun$ \cite{Kocevski2023,Labbe2023,Harikane2023,Maiolino2024,Matthee2024}. Stellar mass seeds struggle to grow to these scales so soon after the Big Bang, however primordial black holes (PBHs) that form from amplified curvature perturbations may do so \cite{Kawasaki2012,Bernal2018,Hooper2024}.. The most stringent constraint on this mechanism arises from the $\mu$-distortion of the CMB black body spectrum. It constrains values of $k$ within the range $50\lesssim k/\Mpc\lesssim10^{4}$ and gives $|\mu|<4.7\times10^{-5}$ as measured by COBE/FIRAS \cite{Fixsen1996,Bianchini2022}.. Balaji and others recently compiled constraints along with future projections and investigated the effect of non-Gaussianity and accretion on them \cite{Balaji2026LRD}. We present their compilation here.

This paper is structured so that section \ref{sec:oqs} reviews the open system approach. The application of this to the inflationary era, and also the closed case, is shown in section \ref{sec:oeft}. Section \ref{sec:spectrum} then constructs the power-spectrum and section \ref{sec:pbh} translates this into the PBH mass function and lifetimes. Finally in section \ref{sec:results}, we present our results and compare them with observations. Section \ref{sec:discussion} explores both the significance and limitations of such a comparison.

\section{Open quantum systems in brief}\label{sec:oqs}

We consider the interaction of system $S$ with an environment $E$, described by total density matrix $\rho$. The properties of $S$ are encoded in its reduced density matrix $\rho_S = \mathrm{Tr}_E\,\rho$. System evolution becomes non-unitary and so measures of the system such as the purity $\mathrm{Tr}\rho_S^2$, and the entropy of entanglement, both vary in time. These quantify the information that is transferred from the system to the environment. Usually, the system will transition from a pure to a mixed state. The timescale for this transition is dependent upon the degree of correlation between the system and environment.

Within the Feynman--Vernon \cite{FeynmanVernon1963} approach the trace is taken over $E$, to generate the effective action functional, $S_{\rm eff}[\phi_+,\phi_-]$, governing the pair of forward and backward directions of the closed time path. When the coupling is linear $g\,\phi\,\mathcal O$ to an environment variable $\mathcal O$ with Gaussian distribution, it is quadratic. Expressed in terms of $\phi_r = \tfrac{12}(\phi_++\phi_-)$ and $\phi_a = \phi_+-\phi_-$, it comprises a causal and imaginary part,
\begin{equation}
S_{\rm eff}\supset-\!\int\phi_a\,\Sigma_R\,\phi_r+\frac{i}{2}\!\int\phi_a\,\mathcal N\,\phi_a .
\label{eq:IF}
\end{equation}
Here schematically $\Sigma_R$ and $\mathcal N$ are equal to $g^2G_R$ and $g^2G_H$, respectively. $G_R$ and $G_H$ are the retarded and Hadamard (symmetrised) second order correlation functions of $\mathcal O$. The retarded kernel, $\Sigma_R$, provides dissipative and memory effects in the dynamical equation. Positivity of the noise kernel ensures that $|e^{iS_{\rm eff}}|$ remains less than or equal to $1$. The two kernels satisfy the Kubo--Martin--Schwinger relation and so there is a link between dissipation and noise. By defining an extra Gaussian random variable $\xi$ it is possible to eliminate the imaginary component and obtain a Langevin like equation,
\begin{equation}
\big[\mathcal D_0+\Sigma_R\big]\phi_r=\xi,\qquad\langle\xi(t)\xi(t')\rangle=\mathcal N(t,t').
\label{eq:Langevin}
\end{equation}
Here $\mathcal D_0$ is the free kinetic operator of the subsyste. The solution of Eq.~\eqref{eq:Langevin} consists of a homogeneous solution determined by the initial conditions and a particular solution which involves both the retarded Green function and the noise. The equal-time statistical (Keldysh) correlator is therefore obtained from the retarded and advanced propagators together with $\mathcal N$.

First, the kernels are not arbitrary. Given an environment, and a calculated spectral function, the kernels have well-defined (and time- and momentum-dependent) form. Thus the associated modelling is parametric rather than predictive. Further, the dynamics is generally non-Markovian. The function $\Sigma_R(t,t')$ is non-zero for a range of $t-t'$. Only if the environmental correlation functions fall off more quickly than any timescale associated to $S$ does one recapture a (Lindblad) Markovian master equation (as in the de Sitter atom models of Ref.~\cite{AkhtarOQE2019}). In describing cosmological perturbations, for which the environment may include short wavelength modes, heavy fields and/or further light fields, the memory time is not parametrically brief. We thus retain the general kernel form.

\section{Open effective field theory of inflation}\label{sec:oeft}

\subsection{Keldysh variables and the quadratic action}

In the effective theory of inflation the Goldstone mode $\pi$ of broken time translations is doubled into $\pi_\pm$. We use the average and difference fields
\begin{equation}
\pi_r=\tfrac12(\pi_++\pi_-),\qquad \pi_a=\pi_+-\pi_-,\qquad \pi_\pm=\pi_r\pm\tfrac12\pi_a ,
\label{eq:keldysh}
\end{equation}
and the reduced evolution follows from $S_{\rm eff}[\pi_+,\pi_-]=S_\pi[\pi_+]-S_\pi[\pi_-]+S_{\rm IF}$. Unitarity of the underlying theory requires $S_{\rm eff}[\pi_r,0]=0$, $S_{\rm eff}[\pi_r,\pi_a]=-S^{*}_{\rm eff}[\pi_r,-\pi_a]$ and $\operatorname{Im}S_{\rm eff}\ge0$. The first requirement is that the forwards and backwards histories should be equivalent; the second is that the reduced density matrix should be hermitian and the third that the influence kernel is limited. Collectively, this ensures that each term has at least one $\pi_a$ . Odd powers of $\pi_a$ produce real terms and account for transport and dissipation. Even powers are imaginary and relate to noise \cite{ChoudhuryEtAl2024OpenEFT}. As the environment only violates time translation invariance via the background, $\pi_r$ undergoes non-linear time translation and boost transformations. $\pi_a$ however, transforms linearly. This determines the allowed operators and for example connects the dissipative term to a cubic interaction of equal strength.

In de Sitter space, in the decoupling limit and with at most one derivative per field, the quadratic action for the canonically normalised fields reads
\begin{align}
S^{(2)}_{\rm eff}=\int\dd^4x\Big\{&a^2\pi_r'\pi_a'-c_s^2a^2\,\partial_i\pi_r\partial^i\pi_a\nonumber\\
&-a^3\Gamma\,\pi_r'\pi_a+i\big[\beta_1a^4\pi_a^2\nonumber\\
&-(\beta_2-\beta_4)a^2\pi_a'^2+\beta_2a^2(\partial_i\pi_a)^2\big]\Big\},
\label{eq:action}
\end{align}
with primes denoting conformal-time derivatives. The first line is the unitary kinetic term with sound speed $c_s$. The second line contains a friction term controlled by $\Gamma$ and the noise controlled by $\beta_{1,2,4}$. Writing the imaginary term $\beta_1a^4\pi_a^2$ with an auxiliary Gaussian field $\xi$ turns the equation of motion for each Fourier mode into
\begin{gather}
\pi_k''+(2H+\Gamma)a\,\pi_k'+c_s^2k^2\pi_k=a^2\xi_k,\nonumber\\
\langle\xi\xi\rangle\propto\frac{2\beta_1}{a^4}\,\delta(\tau-\tau').
\label{eq:langevin}
\end{gather}
Both $\Gamma$ (dimension of energy) and $\beta_1$ (energy squared) are dimensionful and only have meaning relative to $H$ and $H^2$. The curvature perturbation follows from $\zeta=-H\pi/f_\pi^2$. For $\Gamma\gg H$ the noise-driven part of the spectrum scales as $\beta_1\sqrt{H/\Gamma}$, and for $\Gamma\ll H$ as $\beta_1$ alone \cite{ChoudhuryEtAl2024OpenEFT}. In the first regime friction removes the noise injected at early times, so only the recent past contributes, and in the second the injected noise accumulates over many Hubble times.

The reference also demonstrates that the above pattern can be realised by a model comprising of inflaton interacting with a heavy complex scalar, that possesses a softly broken $U(1)$ symmetry. The latter has a thin region of instability within which it is generated (sub-Hubble). These then constitute the medium in which inflaton fluctuations are damped. Within this model, a non-linear Langevin equation governing $\pi$ includes a damping rate $\Gamma$, self-interactions of order $\Gamma$ as well as a noise term. Each of these components is associated with a part of the open action. Thus this is a specific example of an open EFT. However, it does not represent the fundamental model from which our reference spectra arise.

\subsection{Tadpoles and the closed limit}\label{sec:closed}

The closed effective theory of inflation is $S=\int\dd^4x\sqrt{-g}\,[\tfrac12\Mpl^2R-\Lambda(t)-c(t)g^{00}]$, with $c=-\Mpl^2\dot H$ and $\Lambda=\Mpl^2(3H^2+\dot H)$ \cite{Cheung2008}. Restoring time diffeomorphisms through $t\to t+\pi$ and expanding to first order in $\pi$, the terms linear in $\pi$ are $a^3[-\dot\Lambda\pi+\dot c\,\pi+2c\,\dot\pi]$. Integrating the last term by parts, the coefficient of $\pi$ is $-a^3(\dot\Lambda+\dot c+6Hc)$, and requiring it to vanish gives $\dot\Lambda+\dot c+6Hc=0$. This is not a new equation. It follows from the two Friedmann relations $3\Mpl^2H^2=c+\Lambda$ and $-\Mpl^2\dot H=c$.

In the open theory the unitarity constraints force the action to start linear in $\pi_a$, so the only tadpoles are $\gamma_0\pi_a+\alpha_0\dot\pi_a$. Rotating the two closed-theory tadpole terms to the Keldysh basis gives exactly this form, with $\alpha_0=2c$ and $\gamma_0=\dot c-\dot\Lambda$. The condition that they cancel after integration by parts, $-\gamma_0+\dot\alpha_0+3H\alpha_0=0$, is then identical to the closed-theory relation, since $-\gamma_0+\dot\alpha_0+3H\alpha_0=\dot\Lambda+\dot c+6Hc$. No separate background equation is needed in the open case. The background is fixed by the slicing and by the total energy density, which does not distinguish the inflaton from the environment. The difference appears only in the fluctuations, through Eq.~\eqref{eq:action}. This is why the background histories of the open and closed reference spectra can be taken to be identical, and why the comparison in Sec.~\ref{sec:results} isolates the effect of the friction and noise terms.

For the sound speed, expanding the closed action to second order and adding the operator $\tfrac12M_2^4(\delta g^{00})^2$ gives
\begin{equation}
c_s^{-2}=1-\frac{2M_2^4}{\Mpl^2\dot H}=1+\frac{2M_2^4}{\Mpl^2|\dot H|}.
\label{eq:cs-closed}
\end{equation}
In the open theory the same quantity is $c_s^{-2}=1-2\alpha_1/\alpha_0$, where $\alpha_0=2\Mpl^2|\dot H|$ is fixed by the tadpole condition. Matching the kinetic and gradient coefficients of the two quadratic actions gives $\alpha_1=-2M_2^4$, so that
\begin{equation}
c_s^{-2}=1-\frac{\alpha_1}{\Mpl^2|\dot H|}
\label{eq:cs-open}
\end{equation}
reduces to Eq.~\eqref{eq:cs-closed}. The two descriptions share one sound speed and differ only in $\Gamma$ and $\beta_i$, which are absent from the closed theory. The same relation is used for Galileon inflation in Ref.~\cite{PBHReviewRef074}. Table~\ref{tab:dict} collects the correspondence.

\begin{table}[t]
\centering\small
\caption{Closed effective theory of inflation and its open generalisation, written in the Keldysh variables of Eq.~\eqref{eq:keldysh}.}
\label{tab:dict}
\begin{tabular}{lll}
\toprule
 & Closed & Open\\
\midrule
Tadpole terms & $\dot\Lambda+\dot c+6Hc=0$ & $-\gamma_0+\dot\alpha_0+3H\alpha_0=0$\\
Kinetic term & $-\Mpl^2\dot H+2M_2^4$ & $\tfrac12(\alpha_0-2\alpha_1)$\\
Gradient term & $-\Mpl^2\dot H$ & $\tfrac12\alpha_0$\\
Sound speed & $1-2M_2^4/\Mpl^2\dot H$ & $1-2\alpha_1/\alpha_0$\\
Friction & none & $\Gamma$ (from $\gamma_1$)\\
Noise & none & $\beta_1,\beta_2,\beta_4$\\
\bottomrule
\end{tabular}
\end{table}
\FloatBarrier

\section{Three-stage history and the spectrum}\label{sec:spectrum}

\subsection{Mode equation and matching}

In each phase $I\in\{\mathrm{SR1},\mathrm{USR},\mathrm{SR2}\}$ the reduced mode obeys a damped equation of the type of Eq.~\eqref{eq:langevin} with constant coefficients,
\begin{equation}
v_I''-\frac{2+\Gamma_I/H_I}{\tau}\,v_I'+c_{sI}^2k^2v_I=0,\qquad
\nu_I=\frac32+\frac{\Gamma_I}{2H_I}.
\label{eq:phase}
\end{equation}
Within a phase $H$, $c_s$ and $\Gamma$ are treated as constants, so a change of $\Gamma_I$ at a junction represents a change in how strongly the perturbations couple to the environment, for example because the inflaton velocity, and with it the coupling to the heavy sector, changes during USR. The solutions are Hankel functions of order $\nu_I$, which reduce to the de Sitter mode functions for $\nu_I=3/2$. In SR1 the modes start in the Bunch--Davies vacuum deep inside the horizon, where the friction term is negligible against $c_sk$, so the open and closed solutions agree at early times. For $x\ll1$ the dominant branch is $H^{(1)}_\nu(x)\simeq-i\,2^\nu\Gamma(\nu)\,x^{-\nu}/\pi$, so a mode of index $\nu$ gives a spectrum $\propto k^{3-2\nu}$ with a normalisation relative to the de Sitter case of
\begin{equation}
\mathcal G(\nu)=2^{2\nu-3}\Big[\frac{\Gamma(\nu)}{\Gamma(3/2)}\Big]^2,\quad
\ln\mathcal G\!\left(\tfrac32+\delta\right)\simeq2\delta\big[\ln2+\psi(\tfrac32)\big],
\label{eq:Gamma}
\end{equation}
where $\psi$ is the digamma function. For small dissipation the correction is therefore close to one, and it tilts the spectrum by $\Delta n_s=-2\delta=-\Gamma/H$.

At a junction $\tau_j$ between phases the mode and its conjugate momentum are continuous,
\begin{equation}
\zeta^{(I)}_k(\tau_j)=\zeta^{(I+1)}_k(\tau_j),\qquad \zeta^{(I)\prime}_k(\tau_j)=\zeta^{(I+1)\prime}_k(\tau_j).
\label{eq:junction}
\end{equation}
This fixes the Bogoliubov coefficients $(A_I,C_I)$ of each phase, with $|A_I|^2-|C_I|^2=1$ for a canonically normalised basis, and the Wronskian of the mode with its conjugate is then the same in every phase. If the normalisation changes from one phase to the next, a coefficient can satisfy Eq.~\eqref{eq:junction} and still violate this identity, so the Wronskian has to be reported together with any spectrum. For the sudden SR1$\to$USR transition at $\tau_s$ in the de Sitter limit the coefficients take the closed form \cite{PBHReviewRef074}
\begin{align}
A_2&=1-\frac{3}{2i\,(kc_s\tau_s)^3}\big[1+(kc_s\tau_s)^2\big],\nonumber\\
C_2&=-\frac{3\,(1+ikc_s\tau_s)^2}{2i\,(kc_s\tau_s)^3}\,e^{-2ikc_s\tau_s}.
\label{eq:bogo}
\end{align}
Both grow as $(kc_s|\tau_s|)^{-3}$ for modes that are far outside the horizon at the transition, and the interference of the two terms produces the oscillating peak in $\spec(k)$ seen in Figs.~\ref{fig:spec-usr} and \ref{fig:shifts}. Sharp transitions of this kind and their smoothing are reviewed in Ref.~\cite{ChoudhurySami2024Review}. The abrupt junctions are an idealisation: a transition of finite duration smooths the oscillations in $\spec(k)$ and lowers the peak, and it matters once the duration approaches the oscillation period of the mode.

\subsection{Spectrum in each stage}

The dimensionless spectrum is evaluated from the late-time curvature mode,
\begin{equation}
\spec(k)=\frac{k^3}{2\pi^2}\,|\zeta_k|^2 ,\qquad \zeta_k=-\frac{H}{f_\pi^2}\,v_k ,
\label{eq:spec}
\end{equation}
where $f_\pi^4=\alpha_0-2\alpha_1$ sets the canonical normalisation. With Bunch--Davies initial conditions ($A_1=1,\ C_1=0$) the SR1 spectrum is nearly scale invariant, with the index and Gamma-function factor of Eqs.~\eqref{eq:phase} and \eqref{eq:Gamma}. In USR the growing superhorizon mode scales as $\zeta_k\propto a^3$, so the power grows as $\spec\propto e^{6(N-N_s)}$ after the first transition at $N_s$. This gives an envelope for the peak: a USR stage of $\Delta N$ e-folds can raise the power by at most about $e^{6\Delta N}$. For $\Delta N=3$ this is $e^{18}\simeq6.6\times10^{7}$. The reference spectra rise from the CMB value of about $2\times10^{-9}$ to $10^{-5}$ (closed) and $10^{-2}$ (open), factors of $5\times10^{3}$ and $5\times10^{6}$, both below the envelope.

After the second transition the SR2 spectrum is $\spec=(k^3/2\pi^2)(H^2/f_\pi^4)\,|A_3f_3+C_3f_3^{*}|^2$, with $(A_3,C_3)$ obtained from both matchings. Taking Bunch--Davies values in each phase separately would discard the transfer from SR1 and USR, so the physical spectrum is built from the globally matched mode. The noise adds a statistical contribution. It is the sum, over all earlier times, of the noise injected at that time with strength $\beta_1$, propagated to the end of inflation by the retarded Green function of Eq.~\eqref{eq:langevin}. Noise injected while a mode is deep inside the horizon oscillates and averages out, and noise injected after horizon exit is frozen in with the mode, so the main contribution comes from the few e-folds around horizon crossing. Because this piece depends on the Green function of each phase, it cannot be added to the coherent mode-matched piece as a free multiplicative factor. In the reference spectra the open amplitude is instead fixed directly, as discussed in Sec.~\ref{sec:discussion}.

\subsection{E-fold budget}

\begin{figure}[!t]
\centering
\includegraphics[width=\columnwidth]{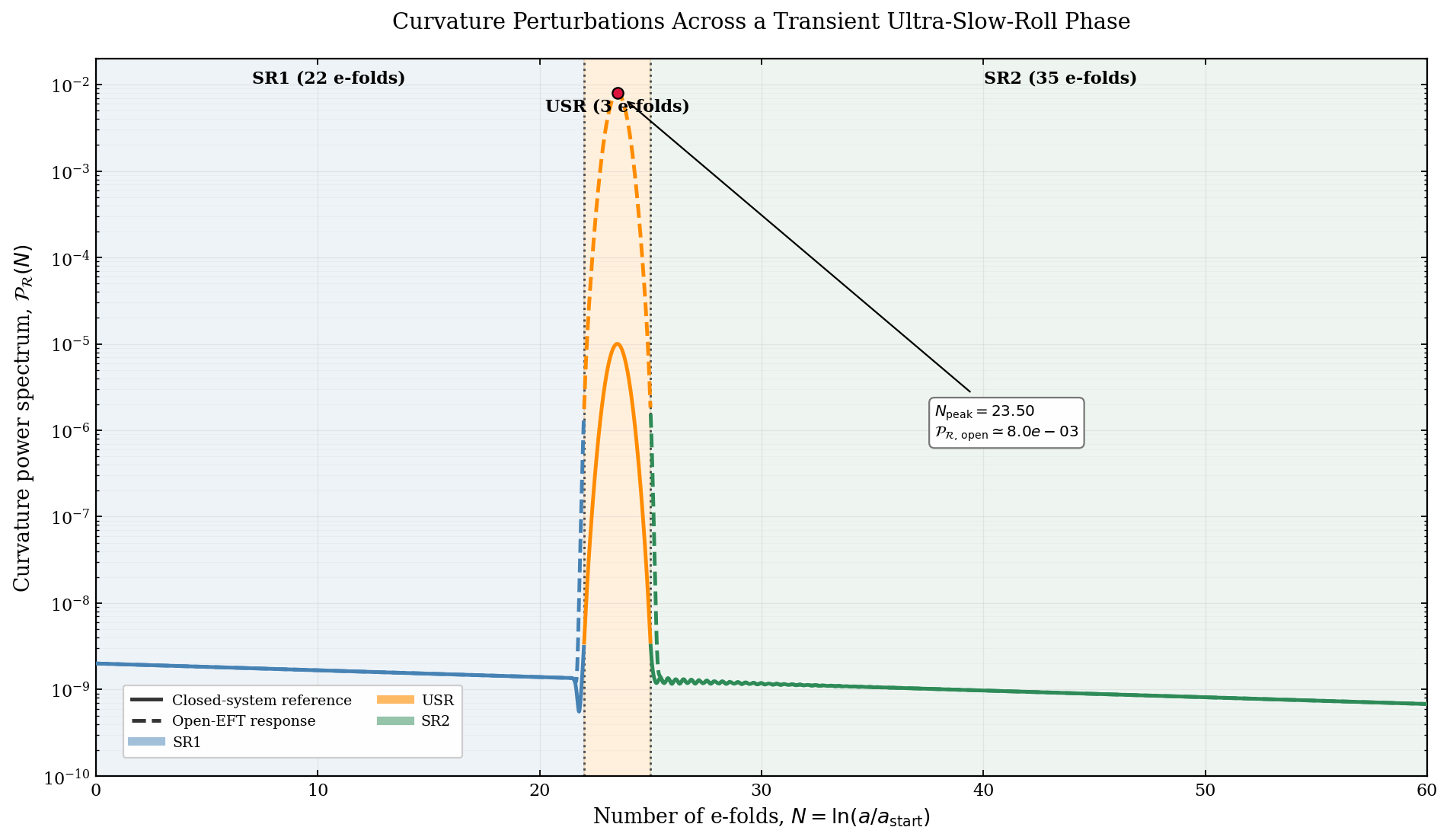}
\caption{Curvature spectrum as a function of the number of e-folds $N$ through SR1 (22 e-folds), USR (3) and SR2 (35). The dashed curve is the open-EFT response, peaking at $N_{\rm peak}\simeq23.5$ with $\spec\simeq8\times10^{-3}$; the solid curve is the closed reference, with a peak near $10^{-5}$. The vertical axis is labelled $\mathcal P_{\mathcal R}$ in the figure.}
\label{fig:efold}
\end{figure}

The history used below has 22 e-folds of SR1, 3 of USR and 35 of SR2, 60 in total, with the USR interval running from $N_s=22$ to $N_e=25$. Figure~\ref{fig:efold} shows the spectrum as a function of $N$. In USR the background evolves as $\epsilon_H\propto e^{-6(N-N_s)}$, and the open response peaks at $N_{\rm peak}\simeq23.5$, in the middle of the USR interval, at about $8\times10^{-3}$ in this evolution plot. The reference spectrum used for the abundance has a peak of $10^{-2}$, the same order. The closed reference peaks near $10^{-5}$.

Since modes cross the horizon at $k\propto e^{N}$, a USR stage of $3$ e-folds spans a factor $e^{3}\simeq20$ in wavenumber, which sets the order of magnitude of the width of the peak in $\log k$ and is the same width that we find in Figs.~\ref{fig:spec-usr} and \ref{fig:aligned}. The 22 e-folds of SR1 before the transition contain the modes seen in the CMB, and the 35 e-folds of SR2 after it account for the remaining expansion up to the end of inflation, so that the total of 60 e-folds is enough to solve the horizon problem. The open and closed references share this background. Only the mode dynamics differ, through $\Gamma$ and $\beta_i$, so the e-fold budget does not distinguish between them. Three parameters enter different parts of the problem. The slow-roll parameter $\epsilon_{\rm SR1}$ sets the initial normalisation, the late-time $\eta_H^{\rm SR2}$ controls the background evolution after the USR stage, and the inflationary Hubble rate $H_{\rm inf}$ sets the overall scale through $\spec\propto H_{\rm inf}^2/\epsilon_H$. A change of $\epsilon_{\rm SR1}$ at fixed $H_{\rm inf}$ therefore moves the CMB plateau, while a change in the length of the USR stage moves the height of the peak exponentially.
\FloatBarrier

\section{From the spectrum to black holes}\label{sec:pbh}

\subsection{Mass, abundance and required variance}

A mode that re-enters the horizon at $k=aH$ in radiation domination collapses to a black hole of mass $M_{\PBH}=\kappa M_H$, where $M_H=4\pi\Mpl^2/H$ is the mass inside one Hubble volume at $\rho=3\Mpl^2H^2$ and $\kappa\simeq0.2$ is the collapse efficiency. Expressing $H$ at horizon entry through $k$ with the entropy-conserving relation between temperature and scale factor gives, for $g_*$ relativistic species,
\begin{align}
M_{\PBH}(k)=1.13\times10^{15}&\Big(\frac{\kappa}{0.2}\Big)\Big(\frac{g_*}{106.75}\Big)^{-1/6}\nonumber\\
&\times\Big(\frac{k}{0.05\,\Mpc}\Big)^{-2}\Msun .
\label{eq:mass}
\end{align}
For $10^{6}$--$10^{10}\,\Msun$ the wavenumbers run from $1.7\times10^{3}$ down to $1.7\times10^{1}\,\Mpc$, and $k=1.68\times10^{2}\,\Mpc$ gives $10^{8}\,\Msun$. Because $M_{\PBH}\propto k^{-2}$, a change of wavenumber by a factor of ten changes the mass by a factor of one hundred.

For Gaussian statistics the density contrast on superhorizon scales is $\delta=\tfrac49(k/aH)^2\zeta$. Smoothing with a Gaussian window of radius $1/k_{\PBH}$ gives the variance
\begin{equation}
\varsigma^2=\frac{16}{81}\int_0^\infty\frac{\dd k}{k}\Big(\frac{k}{k_{\PBH}}\Big)^4e^{-(k/k_{\PBH})^2}\,\spec(k),
\label{eq:variance}
\end{equation}
and the mass fraction collapsing at horizon entry is the Press--Schechter tail \cite{PressSchechter1974,Musco2005,YoungByrnesSasaki2014}
\begin{equation}
\Upsilon=\frac{\kappa}{2}\,\operatorname{erfc}\!\Big(\frac{\delta_c}{\sqrt2\,\varsigma}\Big),\qquad \delta_c=0.414 .
\label{eq:beta}
\end{equation}
The factor $\kappa/2$ includes the usual factor of two of the Press--Schechter construction. Radiation redshifts faster than the black holes, so $\Upsilon$ grows until matter--radiation equality, and entropy conservation converts it into the present fraction of dark matter in PBHs,
\begin{align}
f_{\PBH}=1.68\times10^{8}&\Big(\frac{\kappa}{0.2}\Big)^{1/2}\Big(\frac{g_*}{106.75}\Big)^{-1/4}\nonumber\\
&\times\Big(\frac{M_{\PBH}}{\Msun}\Big)^{-1/2}\Upsilon .
\label{eq:fpbh}
\end{align}
Since $\Upsilon\propto\exp(-\delta_c^2/2\varsigma^2)$, the abundance depends exponentially on $\delta_c/\varsigma$, and we evaluate $\ln f_{\PBH}$ directly to avoid underflow. A change of $\delta_c$ from $0.414$ to $0.45$ at fixed variance changes $f_{\PBH}$ by two to three orders of magnitude at $\varsigma=0.05$, so the threshold is the most sensitive parameter of this step.

Inverting Eq.~\eqref{eq:fpbh} gives the variance a spectrum has to supply. With $\delta_c=0.414$ and $\kappa=0.2$, reaching $f_{\PBH}=0.01$ to $1$ at $10^{8}\,\Msun$ needs $\varsigma=0.091$ to $0.12$ ($\varsigma^2=8.4\times10^{-3}$ to $1.5\times10^{-2}$); at $10^{6}$ and $10^{9}\,\Msun$ the ranges are $0.083$--$0.10$ and $0.097$--$0.13$. The required variance grows with mass because of the factor $M_{\PBH}^{-1/2}$. A related issue is overproduction: a peak that is high enough to give an appreciable $f_{\PBH}$ at one mass can exceed the observational limits at neighbouring masses, and the same spectrum must also respect the CMB and the distortion limits \cite{ChoudhurySami2024Review}. Non-Gaussian corrections and the finite width of the peak change the threshold and are not included \cite{Young2020,PiEtAl2025}.

\subsection{Hawking evaporation}

A black hole of mass $M$ loses mass by Hawking radiation \cite{PBHReviewRef014}. Treating the horizon, of area $16\pi G^2M^2/c^4$, as a black body at the Hawking temperature $T_H=\hbar c^3/(8\pi Gk_BM)$, the Stefan--Boltzmann law gives a luminosity $L=\hbar c^6/(15360\pi G^2M^2)$. Integrating $\dd(Mc^2)/\dd t=-L$ gives the lifetime
\begin{equation}
t_{\rm ev}=\frac{5120\pi G^2M^3}{\hbar c^4}\simeq2.1\times10^{67}\Big(\frac{M}{\Msun}\Big)^{3}\,\mathrm{yr},
\label{eq:evap}
\end{equation}
for photons only and without greybody factors; further species change the prefactor \cite{Page1976}. The $M^3$ scaling means that the lifetime rises by three orders of magnitude for each decade in mass. For $M=10^{8}\,\Msun$ the luminosity is $L\simeq9\times10^{-45}$ W, a mass loss of about $10^{-61}$ kg s$^{-1}$, and the Hawking temperature is $T_H\simeq6\times10^{-16}$ K, far below the CMB temperature of $2.7$ K. The estimate therefore applies only to a black hole in empty space. A hole of this mass in the present Universe absorbs CMB radiation with a geometric-optics cross section $27\pi(GM/c^2)^2\simeq1.8\times10^{24}$ m$^2$, which gives about $6\times10^{18}$ W, some $10^{62}$ times its emission. The horizon also grows by accreting gas, which is the process that, for the LRDs, is expected to dominate the later mass history \cite{Balaji2026LRD}. The lifetime of Eq.~\eqref{eq:evap} is thus a statement that the holes do not decay, and the relevant question for their mass is accretion.
\FloatBarrier

\section{Results}\label{sec:results}

\subsection{Spectra across the three stages}

\begin{figure*}[!t]
\centering
\includegraphics[width=0.92\textwidth]{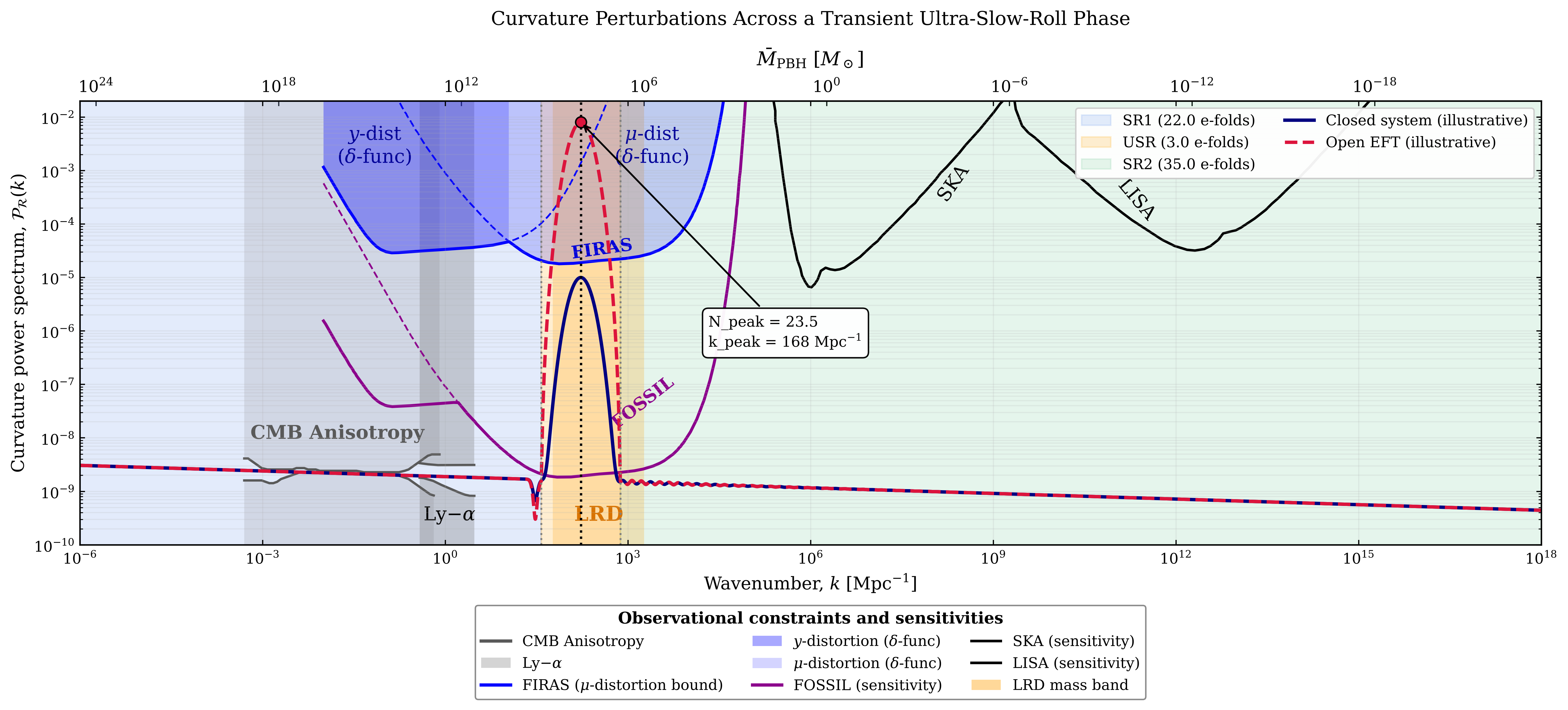}
\caption{Open (dashed red) and closed (solid blue) curvature spectra across a transient USR phase, with the SR1, USR and SR2 intervals shaded and the peak marked at $N_{\rm peak}=23.5$, $k_\star=168\,\Mpc$. The curves are the constraints and forecasts of Ref.~\cite{Balaji2026LRD}. The upper axis gives the PBH mass at formation, and the orange band is the LRD mass range. The vertical axis is labelled $\mathcal P_{\mathcal R}$ in the figure.}
\label{fig:spec-usr}
\end{figure*}

Figure~\ref{fig:spec-usr} shows the open and closed spectra as functions of wavenumber for the same three-stage history, with the constraints and forecasts of Ref.~\cite{Balaji2026LRD}. The peak is located at $k_\star=168\,\Mpc$, in the USR window, which marks the end of the nearly flat SR1 plateau and the start of the oscillating SR2 tail. The observational curves are the CMB-anisotropy \cite{PBHReviewRef215} and Lyman-$\alpha$ \cite{Bird2011} limits, the COBE/FIRAS $y$ and $\mu$ bounds \cite{Fixsen1996,Bianchini2022}, the forecast reach of FOSSIL \cite{AghanimFOSSIL2026,Cyr2026}, and the SKA \cite{Dewdney2009,Gow2021} and LISA \cite{Auclair2023} sensitivities. They were placed on the same axes without rescaling.

\begin{figure*}[!t]
\centering
\includegraphics[width=0.8\textwidth]{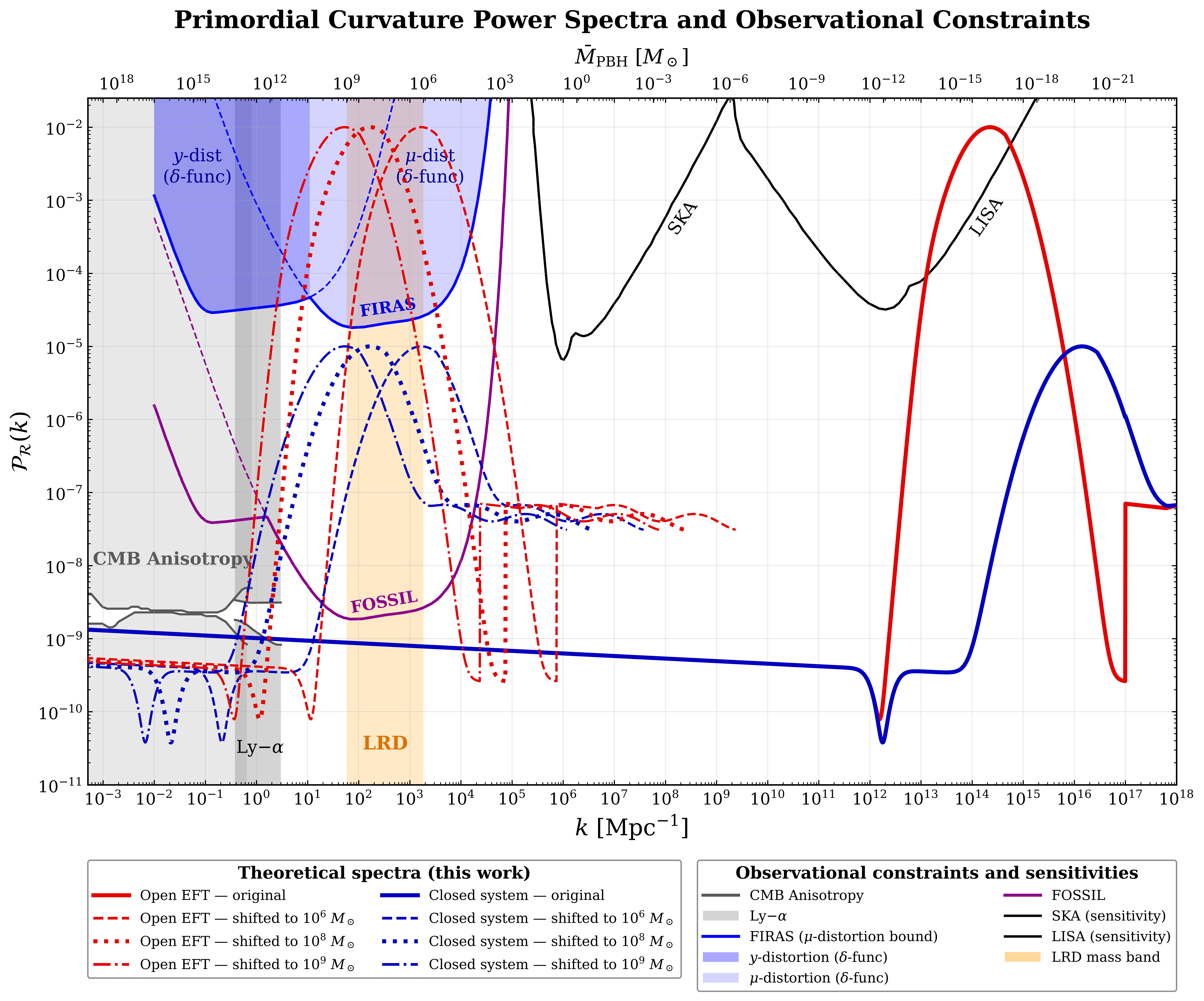}
\caption{Open (red) and closed (blue) spectra at their original positions (solid) and shifted to peak at $10^{6}$ (dashed), $10^{8}$ (dotted) and $10^{9}\,\Msun$ (dash-dotted), with the constraints and forecasts of Ref.~\cite{Balaji2026LRD}. The upper axis gives the PBH mass at formation; the orange band is the LRD range.}
\label{fig:shifts}
\end{figure*}

The original open and closed spectra peak at different wavenumbers: the closed one at $k=1.42\times10^{16}\,\Mpc$ and the open one at $2.24\times10^{14}\,\Mpc$, a factor of $63$ (1.8 dex). Without a shift, neither peak lies at a scale where the spectral-distortion data operate, as Fig.~\ref{fig:shifts} shows: the open peak reaches the LISA sensitivity curve, and the closed peak lies at still larger $k$, beyond every curve in the figure. A horizontal shift moves a peak to any target mass while keeping its height, width and tails, so it is a change of scale and not a new mode-function solution. Physically it corresponds to starting the USR stage a different number of e-folds before the end of inflation. Figure~\ref{fig:shifts} shows the two spectra at their original positions and shifted so that the peak lies at $10^{6}$, $10^{8}$ and $10^{9}\,\Msun$.

\begin{figure*}[!t]
\centering
\includegraphics[width=0.8\textwidth]{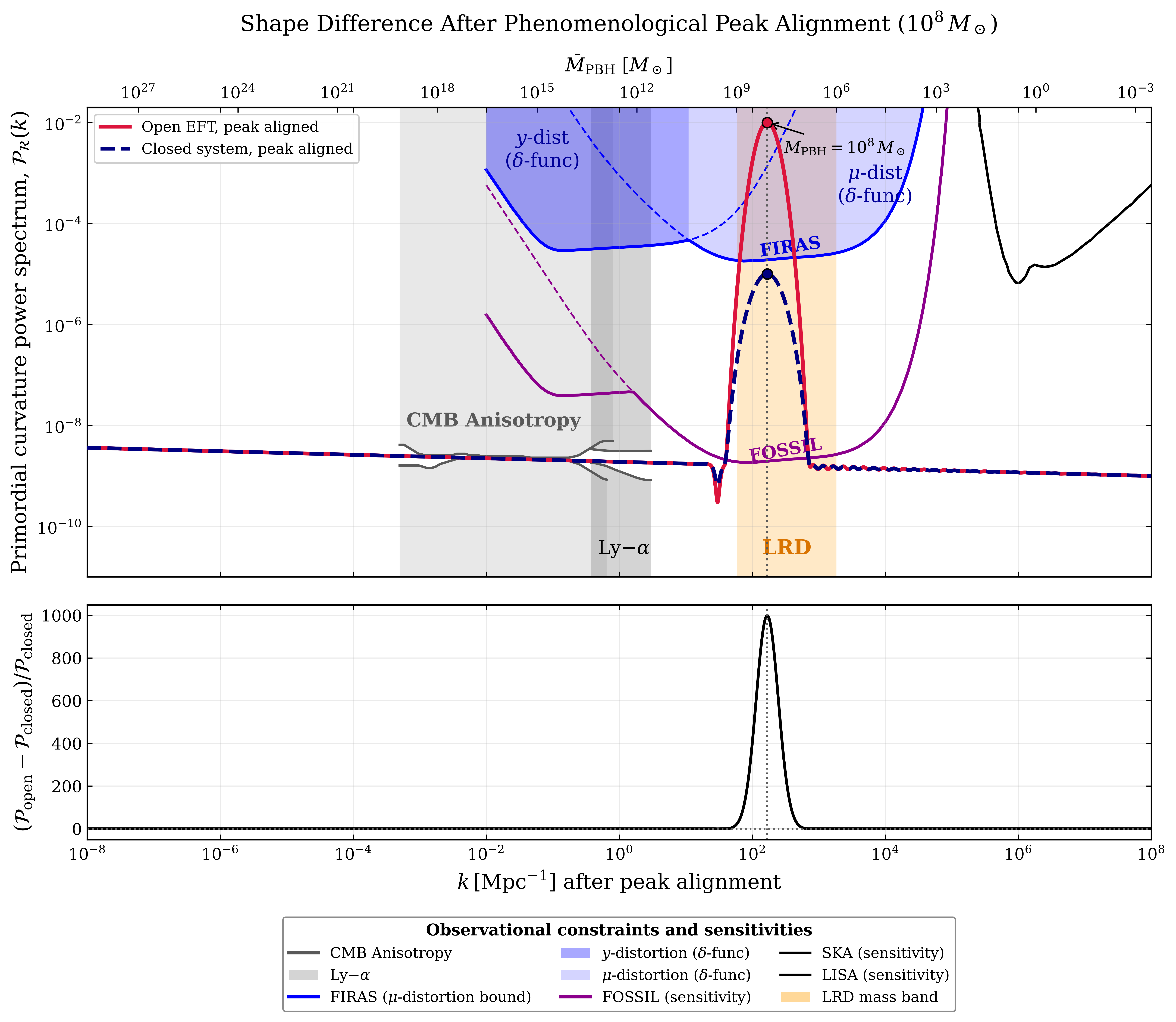}
\caption{Open and closed spectra with peaks aligned at $k_\star=1.68\times10^{2}\,\Mpc$ ($10^{8}\,\Msun$). The upper panel shows the spectra with the constraints of Fig.~\ref{fig:shifts}; the lower panel shows the fractional difference $(\specx{open}-\specx{closed})/\specx{closed}$.}
\label{fig:aligned}
\end{figure*}

At $10^{8}\,\Msun$ the peak is at $k_\star=1.68\times10^{2}\,\Mpc$ (Fig.~\ref{fig:aligned}). The mass--wavenumber relation of the observational compilation, $\bar M_{\PBH}\simeq3.4\times10^{12}(k/\Mpc)^{-2}\Msun$ for $g_*=10.75$, gives $1.2\times10^{8}\,\Msun$ at this wavenumber, in agreement with Eq.~\eqref{eq:mass} within the roughly 20\% set by the normalisation conventions. With the peaks aligned, the two curves coincide away from the maximum, and the fractional difference reaches $(10^{-2}-10^{-5})/10^{-5}\simeq10^{3}$ there. The curves differ only in the peak amplitude, so any difference in the observational consequences comes from that single number.

\subsection{Comparison with the data}

Table~\ref{tab:obs} lists what each observation does at $k_\star$. The CMB-anisotropy and Lyman-$\alpha$ limits end at $k\simeq3\,\Mpc$, and the SKA and LISA curves start at $2\times10^{5}$ and $1.4\times10^{9}\,\Mpc$, so none of them constrains a $10^{8}\,\Msun$ peak. Only the spectral-distortion data cover this scale. The open peak lies a factor $5\times10^{2}$ above the $\mu$ curve and $7$ above the $y$ curve, which excludes it for Gaussian statistics. The closed peak lies below both curves.

\begin{table*}[!t]
\centering\small
\caption{Observations at $k_\star=1.68\times10^{2}\,\Mpc$ ($M_{\PBH}=10^{8}\,\Msun$), from Ref.~\cite{Balaji2026LRD}. The ratio is the peak height ($10^{-2}$ open, $10^{-5}$ closed) divided by the bound; a ratio above one means that the peak lies above the curve. The curves assume a $\delta$-function enhancement.}
\label{tab:obs}
\begin{tabular}{llccc}
\toprule
Observation & Status & Bound on $\spec(k_\star)$ & Open/bound & Closed/bound\\
\midrule
COBE/FIRAS $\mu$ & current & $1.9\times10^{-5}$ & $5.3\times10^{2}$ & $0.53$\\
COBE/FIRAS $y$ & current & $1.4\times10^{-3}$ & $7.2$ & $7.2\times10^{-3}$\\
FOSSIL & forecast & $1.9\times10^{-9}$ & $5.1\times10^{6}$ & $5.1\times10^{3}$\\
CMB anisotropy, Lyman-$\alpha$ & current & \multicolumn{3}{c}{$k_\star$ above their range ($k\lesssim3\,\Mpc$)}\\
SKA & forecast & \multicolumn{3}{c}{$k_\star$ below their range ($k\gtrsim2\times10^{5}\,\Mpc$)}\\
LISA & forecast & \multicolumn{3}{c}{$k_\star$ below their range ($k\gtrsim1.4\times10^{9}\,\Mpc$)}\\
LRD mass band & observed & \multicolumn{3}{c}{$58\le k\le1.8\times10^{3}\,\Mpc$: $k_\star$ inside}\\
\bottomrule
\end{tabular}
\end{table*}

A peak has finite width, so its height alone does not fix $\mu$. Using the standard approximate window function \cite{Chluba2012,Chluba2016},
\begin{align}
\mu&\simeq2.27\int\frac{\dd k}{k}\,\spec(k)\,W_\mu(k),\nonumber\\
W_\mu&=e^{-\frac{(k/1360)^2}{1+(k/260)^{0.3}+k/340}}-e^{-(k/32)^2},
\label{eq:mu}
\end{align}
with $k$ in $\Mpc$, the shifted spectra give $\mu\simeq5\times10^{-2}$ (open) and $5\times10^{-5}$ (closed). The same expression returns $1.8\times10^{-8}$ for the $\Lambda$CDM power law, near the usual $2\times10^{-8}$, so its accuracy is of order tens of per cent. Against the limit $|\mu|<4.7\times10^{-5}$ these are ratios of about $1.1\times10^{3}$ and $1.1$. The open spectrum is therefore excluded by three orders of magnitude, and the closed one is at the limit. Taking the width into account leaves the closed spectrum only marginally compatible with the bound, even though its peak height alone lies a factor two below the curve of Table~\ref{tab:obs}. The FOSSIL forecast lies below both peaks, by factors of $5\times10^{3}$ (closed) and $5\times10^{6}$ (open), so either spectrum would be detectable at this scale if it were realised.

The LRD band, $58\lesssim k/\Mpc\lesssim1.8\times10^{3}$, corresponds to $10^{6}$--$10^{9}\,\Msun$. The peak position lies inside it, as do about 95\% (open) and 90\% (closed) of the width of each peak in $\log k$. Of all observations considered, the LRD band matches the $10^{8}\,\Msun$ spectra best in position and width, and COBE/FIRAS is the decisive limit. The Gaussian benchmark of Ref.~\cite{Balaji2026LRD}, which seeds LRDs without accretion or non-Gaussianity, has a peak of $2\times10^{-3}$ near $k\simeq7\times10^{2}\,\Mpc$. This lies a factor $5$ below our open peak and about $2\times10^{2}$ above our closed peak, so the amplitude relevant for LRD seeding lies between the two reference spectra.

The same spectrum also sources scalar-induced gravitational waves at second order. A peak at $k_\star=168\,\Mpc$ corresponds to a frequency of about $k_\star c/2\pi\simeq2.6\times10^{-13}$ Hz, since $1\,\Mpc\leftrightarrow1.5\times10^{-15}$ Hz. This is four orders of magnitude below the pulsar-timing band and far below LISA, so the gravitational-wave channel cannot test the $10^{8}\,\Msun$ scenario in the near term \cite{Auclair2023,ChoudhurySami2024Review}. The distortion data are the only probe at this scale.

\subsection{Abundance and lifetime}

Evaluating Eqs.~\eqref{eq:variance}--\eqref{eq:fpbh} with $\delta_c=0.414$ gives
\begin{equation}
\log_{10}f^{\rm open}_{\PBH}=-62.3,\qquad \log_{10}f^{\rm closed}_{\PBH}=-5.28\times10^{4}.
\label{eq:fvalues}
\end{equation}
The open spectrum is less suppressed than the closed one by $5.27\times10^{4}$ decades, which reflects how steeply the Gaussian tail depends on the variance. Nevertheless, $f^{\rm open}_{\PBH}\simeq5\times10^{-63}$ is far from any population that could seed the LRDs, so within a Gaussian description neither spectrum produces an appreciable abundance. Raising $\delta_c$ from $0.414$ to $0.430$ and $0.450$ lowers $f_{\PBH}$ in both cases, and the closed case falls faster because its variance is smaller. Inverting Eq.~\eqref{eq:fpbh} at the values of Eq.~\eqref{eq:fvalues} gives the variances that the two spectra supply, $\varsigma\simeq0.024$ ($\varsigma^2\simeq6\times10^{-4}$) for the open spectrum and $\varsigma\simeq8\times10^{-4}$ for the closed one. These are to be compared with the $\varsigma=0.09$--$0.12$ needed for $f_{\PBH}=0.01$--$1$ at this mass. The open spectrum falls a factor of about four below the required $\varsigma$, and since the variance of a peak of fixed shape is proportional to its height, a peak of about $0.1$--$0.2$ would be needed for the same shape. Such an amplitude approaches the regime in which the perturbative treatment of the curvature perturbation is no longer reliable. Table~\ref{tab:summary} collects the numbers that distinguish the two reference spectra.

\begin{table}[t]
\centering\small
\caption{Summary of the reference spectra at $10^{8}\,\Msun$. The $\mu$ values use Eq.~\eqref{eq:mu}; the ratio is to the FIRAS limit $|\mu|<4.7\times10^{-5}$.}
\label{tab:summary}
\begin{tabular}{lcc}
\toprule
Quantity & Closed & Open\\
\midrule
Peak $\spec$ & $10^{-5}$ & $10^{-2}$\\
Original $k_{\rm peak}$ ($\Mpc$) & $1.42\times10^{16}$ & $2.24\times10^{14}$\\
Peak/CMB amplitude & $5\times10^{3}$ & $5\times10^{6}$\\
$\log_{10}f_{\PBH}$ & $-5.28\times10^{4}$ & $-62.3$\\
$\mu$ distortion & $5\times10^{-5}$ & $5\times10^{-2}$\\
$\mu/|\mu|_{\rm FIRAS}$ & $1.1$ & $1.1\times10^{3}$\\
\bottomrule
\end{tabular}
\end{table}

Equation~\eqref{eq:evap} gives $t_{\rm ev}\simeq2.1\times10^{91}$ yr for $10^{8}\,\Msun$, about $1.5\times10^{81}$ times the present age of the Universe, with a Hawking temperature of $6\times10^{-16}$ K. For the specific mass $9.994\times10^{7}\,\Msun$ of the shifted open peak the result is $6.60\times10^{98}$ s, or $2.09\times10^{91}$ yr. Table~\ref{tab:evap} gives the values from $10^{6}$ to $10^{10}\,\Msun$. The mass lost to evaporation over the age of the Universe is a fraction of order $10^{-81}$, and since $T_H$ is far below the CMB temperature these holes accrete rather than evaporate. Evaporation places no constraint on this mass range. If the sound-horizon mapping $c_sk=aH$ were used in Eq.~\eqref{eq:mass}, the mass would be rescaled by $c_s^2$ \cite{PBHReviewRef074} and the lifetime by $c_s^{6}$, which leaves the conclusion unchanged.

\begin{table}[t]
\centering\small
\caption{Wavenumber, Hawking temperature and evaporation time over the SMBH mass range, from Eqs.~\eqref{eq:mass} and \eqref{eq:evap}.}
\label{tab:evap}
\begin{tabular}{cccc}
\toprule
$M_{\PBH}/\Msun$ & $k$ ($\Mpc$) & $T_H$ (K) & $t_{\rm ev}$ (yr)\\
\midrule
$10^{6}$ & $1.7\times10^{3}$ & $6.2\times10^{-14}$ & $2.1\times10^{85}$\\
$10^{8}$ & $1.7\times10^{2}$ & $6.2\times10^{-16}$ & $2.1\times10^{91}$\\
$10^{9}$ & $5.3\times10^{1}$ & $6.2\times10^{-17}$ & $2.1\times10^{94}$\\
$10^{10}$ & $1.7\times10^{1}$ & $6.2\times10^{-18}$ & $2.1\times10^{97}$\\
\bottomrule
\end{tabular}
\end{table}
\FloatBarrier

\section{Discussion}\label{sec:discussion}

The open description changes the spectrum through two terms, the friction $\Gamma$ and the noise $\beta_i$, and leaves the background and the sound speed as in the closed theory. This is the content of the tadpole and sound-speed relations of Sec.~\ref{sec:closed}, and it means that setting the kernels to zero returns the closed theory exactly. The open spectrum is therefore a deformation of the closed one with a definite limit, and the figures compare the two at fixed background. In the reference spectra the noise raises the peak by three orders of magnitude, from $10^{-5}$ to $10^{-2}$. The size of this enhancement is an input, since the open amplitude is normalised by hand and the basis does not satisfy the canonical Wronskian condition. Which environments produce it, and with what $\Gamma$ and $\beta_1$, is not determined by the reference spectra.

The loop-correction constraints on single-field PBH production come from one-loop corrections of cubic interactions that become large at sharp transitions \cite{PBHReviewRef067,PBHReviewRef082}, and Galileon inflation was proposed as a way to remove the offending operator \cite{PBHReviewRef074}. The status of these arguments and of the alternatives is reviewed in Ref.~\cite{ChoudhurySami2024Review}. We have not computed loops here. In the open picture the loops of the traced-out fields are already part of the kernels $\Sigma_R$ and $\mathcal N$, whereas loops of the retained modes remain, so a consistent treatment has to include both. The spectra in this paper should therefore not be read as a resolution of the no-go. They quantify how a given noise amplitude changes the tree-level peak, and what that implies for the abundance and for the observations.

At $10^{8}\,\Msun$ the observational comparison is unambiguous. Only the $\mu$ and $y$ distortions probe this scale, and the open reference spectrum exceeds the FIRAS $\mu$ limit by about $10^{3}$, while the closed one is at the limit. A spectrum of intermediate amplitude would be allowed. Ref.~\cite{Balaji2026LRD} finds that local non-Gaussianity of order one and Eddington-limited accretion allow a peak near $10^{-3}$ to seed LRDs within the FIRAS bound. Neither effect is in our estimate. The amplitude that LRD seeding needs lies between our two reference values, so the relevant range of noise strength lies between the closed and open cases. The planned FOSSIL mission would improve the distortion sensitivity by four orders of magnitude at this scale and would test any peak above $10^{-9}$ \cite{AghanimFOSSIL2026,Cyr2026}. The gravitational-wave channel gives no independent test, since the induced signal at $2.6\times10^{-13}$ Hz lies far below the PTA and LISA bands.

The same results bear on the abundance. Within a Gaussian description, neither reference spectrum supplies the variance of $\varsigma\simeq0.1$ that an appreciable $f_{\PBH}$ at $10^{8}\,\Msun$ requires, and raising the peak to the needed $0.1$--$0.2$ would push the perturbative description to its limit. A viable SMBH-seed population therefore requires, more realistically, a peak of order $10^{-3}$ combined with non-Gaussian statistics and accretion, as in Ref.~\cite{Balaji2026LRD}. For the open EFT this points to the cubic terms of the open action, which control the non-Gaussianity, and to a noise strength fixed by a specified environment. With both in hand, the $\mu$-distortion limit and the LRD mass band would form a joint test of the open effective theory.

\begin{acknowledgments}
S.C.\ thanks the North American Nanohertz Observatory for Gravitational Waves (NANOGrav) collaboration and the National Academy of Sciences (NASI), Prayagraj, India, for electing him as an associate member and a member, respectively. S.C.\ thanks Thomas Colas for helpful discussions that improved the presentation of this article. S.D.\ thanks Arpan Krishna Mitra for academic support and helpful discussions. The authors also acknowledge the wider scientific community for its contributions to the natural sciences.
\end{acknowledgments}

\vspace{4pt}
\noindent\textit{Data availability.} Data sharing is not applicable to this article because no new datasets were generated or analysed in the study.

\bibliographystyle{apsrev4-2}
\bibliography{refs_PRB}

\end{document}